\documentclass[aps,superscriptaddress,twocolumn,twoside,floatfix,pra,nofootinbib,a4paper]{revtex4-2}

\usepackage{amssymb}

\usepackage{dcolumn}% Align table columns on decimal point
\usepackage{bm}% bold math
\usepackage{dsfont}
\usepackage{graphicx,epsfig}

\usepackage{amsmath}
\usepackage{braket}
\usepackage{physics}
\usepackage{caption}

\usepackage{float}
\usepackage[shortlabels]{enumitem}
\usepackage{amsthm}
\usepackage{soul}
\usepackage{booktabs}

\usepackage{blindtext}
\usepackage{color}

\usepackage[colorlinks]{hyperref}
\hypersetup{
	colorlinks = true,
	urlcolor = {blue},
	citecolor = {magenta},
	linkcolor= {blue}
}

\renewcommand{\eqref}[1]{(\ref{#1})}
\newcommand{\figref}[1]{Fig.~\ref{#1}}

\newcommand{\appref}[1]{App.~\ref{#1}}

\newtheorem{lemma}{Lemma}

\newtheorem{result}{Result}

\newtheoremstyle{normaldef}  % name
  {3pt}   % Space above
  {3pt}   % Space below
  {}      % Body font
  {}      % Indent amount
  {\normalfont} % Head font  ← NOT bold
  {.}     % Punctuation after head
  { }     % Space after head
  {}      % Head spec

\theoremstyle{normaldef}

\begin{document}

\title{Maximal prepare-and-measure randomness in every finite dimension}

\author{Carles Roch i Carceller}\email{carles.roch@icfo.eu}
\affiliation{ICFO - Institut de Ciències Fotòniques, The Barcelona Institute of Science and Technology, 08860 Castelldefels, Spain.}

\author{Rafael Chaves}
\affiliation{International Institute of Physics, Federal University of Rio Grande do Norte, 59078-970, Natal, Brazil}

\begin{abstract}

How much private randomness can a finite $d$-dimensional quantum system certify when neither the source nor the measurement device is characterized? If the devices share only classical resources, we certify the ultimate limit of $2\log_2 d$ bits of private randomness per generation round in every finite dimension. An explicit pure state and rank-one extremal measurement yield $d^2$ equiprobable outcomes. A witness that certifies only the pairwise overlaps of the preparations and the kernels of the generation measurement turns this uniformity into certified randomness, without self-testing the full implementation. For qubits, four preparations are necessary and sufficient, and a semidefinite programming relaxation quantifies the robustness of randomness to noise. A no-go result shows that the picture changes once the adversary may also entangle the devices. Every qubit behavior then admits an implementation that is predictable on all inputs, and for $d\geq 3$ the outcomes of up to $d^2-2^{\lceil \log_2(2d) \rceil}$ generation inputs also become predictable. In particular, randomness drawn from a single preparation, as in our protocol, is never secure against such an adversary.

\end{abstract}

\maketitle

\textit{Introduction}.--- At fixed dimension, the structure of a quantum measurement constrains how much private randomness can be certified at each round. A projective measurement on a $d$-dimensional system has at most $d$ outcomes, and therefore produces at most $\log_2 d$ random bits per round. A general positive operator-valued measure (POVM) can have more outcomes, but extremal POVMs have at most $d^2$ nonzero effects \cite{Davies1978,DAriano2005}, suggesting a larger limit of $2\log_2 d$. However, a uniform output distribution does not by itself certify private randomness, since the same statistics could be reproduced by a mixture of predictable strategies whose labels are known to a potential adversary.  Certifying maximal randomness therefore requires showing that the observed statistics cannot be explained by predictable implementations.

The limit is known to be reachable once part of the experiment is trusted. When both the state and the measurement are characterized, $2\log_2 d$ bits is the supremum~\cite{anco2024}, and constructions based on symmetric informationally complete (SIC) measurements~\cite{Renes2004} attain it in dimensions where a SIC exists~\cite{Curran2026}. Trusting the source alone, a generalized measurement still yields two bits from a qubit, even against quantum side information~\cite{bischof2017}. At the other extreme, a Bell experiment certifies the same amount of local randomness in every finite dimension without trusting either device, at the price of distributing entanglement~\cite{farkas2026}.

Between these extremes lies the semi-device-independent prepare-and-measure (PM) scenario \cite{de2026quantum}, in which one device prepares a system and sends it to another device for measurement. Neither device is characterized; the only trusted restrictions are an upper bound on the dimension of the communicated system and the absence of entanglement between the devices. Such a setup has already been used to certify more than the one-bit benchmark associated with projective measurements on a qubit \cite{Mironowicz2024}. Nevertheless, an arbitrary-dimension PM construction that achieves the maximal value while leaving both devices uncharacterized has remained elusive.

Self-testing offers a natural route toward closing this gap \cite{Supic2020}, as it allows one to infer, solely from observable correlations, that the devices realize a desired implementation up to the relevant equivalences. In particular, the PM scenario enables the self-testing of pure-state ensembles and extremal POVMs in arbitrary dimensions \cite{navascues2023}, at the cost of many preparations and measurement settings. However, as we show here, achieving maximal randomness does not require reconstructing the full geometry of the states and measurements. It suffices to certify the pairwise overlaps of the preparations and the kernels of the measurement effects, even when the underlying implementation is not uniquely identified. 

Within this context, we show that the $2\log_2 d$ limit is exactly attainable in every finite dimension against classical side information. We give an explicit construction with a pure state and a rank-one extremal POVM with $d^2$ equiprobable outcomes, without assuming the existence of a SIC measurement. To establish maximal randomness in a black-box scenario, we employ the self-testing witness from Ref.~\cite{navascues2023}, together with a kernel penalization on the generation measurement \cite{tavakoli2020self}. We further work out the construction explicitly for qubits, and obtain a compact certification protocol involving the minimum of four preparations, three binary test settings, and a single four-outcome randomness-generation measurement. We also investigate the robustness of the certification to deviations from the ideal witness value using a semidefinite programming (SDP) relaxation. 

Finally, in the presence of quantum side information, we establish a no-go result proving that randomness cannot be certified from a qubit message, as suggested in Refs.~\cite{pawlowski2011,Woodhead2015}. For $d\geq 3$, all outcomes generated from any prescribed set of up to $d^2-2^{\lceil \log_2(2d) \rceil}$ preparation inputs become fully predictable.\\

\textit{Classical side information}.--- Consider a PM scenario in which Alice's preparation device and Bob's measurement device share a common classical variable $\lambda$ distributed according to $q(\lambda)$. Alice receives $x$ and sends a $d$-dimensional quantum state $\rho_x^{(\lambda)}$ to Bob, who selects $y$ and applies a measurement $\{M_{b|y}^{(\lambda)}\}_b$ receiving an outcome $b$. The observed probabilities have the form
\begin{align}\label{eq:born}
    p(b|x,y) = \sum_\lambda q(\lambda) \tr\!\left(\rho_x^{(\lambda)} M_{b|y}^{(\lambda)}\right) .
\end{align}
The randomness in Bob's outcome for a fixed generation pair $(x^\ast,y^\ast)$ is quantified by the min-entropy $H_{\rm min}=-\log_2(p_g)$. Here,
\begin{align}
    p_g = \sum_\lambda q(\lambda) \max_b \tr\!\left(\rho_{x^\ast}^{(\lambda)} M_{b|y^\ast}^{(\lambda)}\right) ,
\end{align}
is the probability that a malicious eavesdropper, Eve, with access to the classical side-information provided by $\lambda$, guesses Bob's measurement outcome. 

To certify a bound on the randomness of Bob's outcome, we need to maximize Eve's guessing probability over every possible realization compatible with the dimension assumption and the observed data. To restrict the latter, a standard approach is to impose a bound on a linear witness
\begin{align}
    W = \sum_{b,x,y} c_{bxy} p(b|x,y) , 
\end{align}
whose real coefficients $c_{bxy}$ are fixed before the experiment. How much randomness such a witness can certify is settled by our first result.

\begin{result}\label{res:1}
    With classical side information, the maximum certifiable randomness over all finite $d$-dimensional PM experiments is $2\log_2 d$. This bound can be attained in every finite dimension.
\end{result}

The upper bound follows directly from extremality. Consider any realization of the observed probabilities. For each value of $\lambda$, write the generation measurement as a convex combination of extremal POVMs, and let Eve implement one of the extremal POVMs at random. Each selected extremal POVM has at most $d^2$ non-zero effects \cite{Davies1978,DAriano2005}, so at least one of its outcomes has probability of at least $d^{-2}$. Thus, Eve's guessing probability is at least $d^{-2}$. Every behavior has then a compatible realization with $p_g\geq d^{-2}$, which limits the certifiable randomness to $H_{\rm min}\leq 2\log_2 d$.

To prove attainability, we construct a pure state preparation $\ket{\phi}$ and an extremal POVM $\{E_b\}_b$ with $d^2$ outcomes in dimension $d$ that lead to equiprobable outcomes. With $d\geq 2$, consider the collection of $d^2$ vectors,
\begin{align}
     %\!\!\ket{u_b} \!=\! \big\{\ket{j} , \ \ket{j}+\ket{k}, \ \ket{j} + i\ket{k}  \ : \ 1\leq k < j \leq d \big\},
     \ket{u_b} \!\in\! \big\{\ket{j}\big\}_{j=0}^{d-1} \cup \big\{\ket{j}+\ket{k}, \ \ket{j} + i\ket{k} \big\}_{0\leq k < j < d},
\end{align}
where $\ketbra{u_b}{u_b}$ are linearly independent. Now define
\begin{align}
    \ket{s}=\frac{1}{\sqrt{d}}\sum_{j=0}^{d-1} \ket{j}, \ \ket{a_b}=\frac{\ket{u_b}}{\braket{s}{u_b}}, \ S=\sum_{b=0}^{d^2-1} \ketbra{a_b}{a_b} .
\end{align}
All denominators are nonzero by construction and $S\succeq d\mathds1_d\succ0$. With that, we introduce the following extremal POVM and pure state
\begin{align}\label{eq:Eb-phi}
    E_b = S^{-1/2}\ketbra{a_b}{a_b} S^{-1/2}, \quad \ket{\phi}=\frac{1}{d}S^{1/2}\ket{s}.
\end{align}
Since $\braket{s}{a_b}=1$, these operators satisfy
\begin{align}\label{eq:Eb}
    \sum_b E_b = \mathds{1}_d, \quad \braket{\phi}{\phi}=1, \quad \bra{\phi}E_b\ket{\phi} = \frac{1}{d^2}.
\end{align}
To prove extremality of $\{E_b\}_b$, write $\ket{e_b}=S^{-1/2}\ket{a_b}$, $w_b=\braket{e_b}{e_b}$ and $P_b=\ketbra{m_b}{m_b}$ with $\ket{m_b}=\tfrac{1}{\sqrt{w_b}}\ket{e_b}$, so $E_b=w_b P_b$. Suppose $E_b=t F_b + (1-t)G_b$, for $0 < t < 1$ and POVMs $\{F_b\}_b$ and $\{G_b\}_b$. Then, defining $Q_b=\mathds{1}-P_b$, one gets $t\tr(F_b Q_b)+(1-t)\tr(G_b Q_b)=t\norm*{Q_b F_b^{1/2}}^2+(1-t)\norm*{Q_b G_b^{1/2}}^2=0$, which implies $\norm*{Q_b F_b^{1/2}}^2=0$, where all norms are Hilbert–Schmidt norms. However, since $\norm*{A}^2=0$ if and only if $A=0$, then $Q_b F_b^{1/2}=0$ and $F_b= f_b P_b$. Completeness implies $\sum_b(f_b-w_b)P_b=0$, and together with linear independence leads to $f_b=w_b$, thus $F_b=E_b$. Similarly for $G_b$, concluding that $\{E_b\}_b$ is indeed extremal. This construction establishes exact attainment without needing a SIC existence assumption \cite{Curran2026}, and resolves the pure-state exact attainment question of Ref.~\cite{anco2024}.  \\

\textit{The black-box certification}.--- A full self-test would identify the states and measurements from the data up to the relevant equivalences, and such tests exist for pure preparations and extremal POVMs in every dimension~\cite{navascues2023}. Certifying randomness needs much less. Two ingredients of that construction suffice, namely a witness that certifies the pairwise overlaps of pure preparations and a penalty that certifies the kernels of the extremal POVM. For each target effect $E_b$, choose an orthonormal basis of its kernel $\{\ket{z_{bk}}\}_{k=1}^{d-1}$, and include these states and $\ket{\phi}$ among the preparations.

\begin{lemma} [Preparation overlaps, Ref.~\cite{navascues2023}]
    Let $\psi=\{\rho_i\}_{i=1}^{N}$ with $\rho_i=\ketbra{\psi_i}{\psi_i}$ be a collection of pure quantum states in dimension $d$ such that $\sum_i \alpha_i \rho_i=\tfrac{1}{d}\mathds{1}_d$ for some real positive coefficients $\{\alpha_i\}_{i=1}^{N}$. For binary measurement settings $y_{ij}$, define $c_{ij}=\alpha_i \alpha_j \norm{\rho_i-\rho_j}_{1}$ and $S_{ij}=p(+|i,y_{ij})-p(+|j,y_{ij})$. The witness 
    \begin{align}\label{eq:witness}
        W_{\psi} = \sum_{i<j}c_{ij} S_{ij} \leq 1-\frac{1}{d},
    \end{align}
    attains its upper bound on the target ensemble. Furthermore, for actual $d$-dimensional preparations $\{\bar{\rho}_i\}_{i=1}^{N}$, a value $W_{\psi}\geq 1-\tfrac{1}{d}-\varepsilon$ implies
    \begin{align}
        1-\tr(\bar{\rho}_i^2)&\leq \mathcal{O}(\varepsilon) , \nonumber  \\
        \abs{\tr(\bar{\rho}_i\bar{\rho}_j)-\tr(\rho_i\rho_j)}&\leq \mathcal{O}(\sqrt{\varepsilon}) ,
    \end{align}
    for every $i$ and $j$.
\end{lemma}

Here $\norm{\rho_i-\rho_j}_1=2\sqrt{1-\tr(\rho_i\rho_j)}$, and the ideal $+$ effect projects onto the positive eigenspace of $\rho_i-\rho_j$. The required positive weights $\alpha_i$ can always be obtained by completing the initial list \cite{navascues2023}. Set $T=\sum_i\rho_i$, $\eta=\tfrac{1}{d\lambda_{\rm max}(T)}$ and $R=\tfrac{1}{d}\mathds{1}_d - \eta T$, give every initial state a weight $\alpha_i=\eta$ and then add an eigenstate for each positive eigenvalue of $R$, using that eigenvalue as its weight. Since $R\succeq 0$ is singular, at most $d-1$ states are added. Thus, $N\leq d^2(d-1)+d$, and the witness uses $N(N-1)/2$ binary settings.

We now add the generation setting $y^\ast$ and include a kernel-penalized term \cite{tavakoli2020self}. This leads to the complete witness \cite{navascues2023}
\begin{align}\label{eq:full-witness}
    W = W_{\psi} - \sum_{b=0}^{d^2-1}\sum_{k=1}^{d-1} p(b|z_{bk},y^\ast) \leq 1-\frac{1}{d} .
\end{align}
The target implementation attains equality. Saturation forces the preparation overlaps to their target values and every penalty to zero. These conditions suffice for certifying $2\log_2 d$ bits of randomness at the outcome. 

To see this, write $Z_{bk}=\ketbra{z_{bk}}{z_{bk}}$ for the target kernel projectors. For any saturating realization, let $Z_{bk}'$ denote the corresponding actual projectors. For fixed $b$, their certified overlaps make them mutually orthogonal, so $P_b'=\mathds{1}_d-\sum_{k=1}^{d-1}Z_{bk}'$ is rank-one. Zero penalties and positivity imply $M_{b|y^\ast}=t_b P_b'$ for some $t_b\geq 0$. Since $\tr(Z_{bk}Z_{b'k'})=\tr(Z_{bk}'Z_{b'k'}')$, the overlaps fix the Hilbert-Schmidt Gram matrix of the target supports $P_b=\tfrac{1}{w_b}E_b$, i.e.~$G_{bc}=\tr(P_{b}P_{c})=\tr(P_{b}'P_{c}')$. Completeness forces $G\vec{w}=G\vec{t}=\vec{1}$, and since $G$ is invertible by linear independence, $t_b=w_b$ for all $b$. The effects of the implemented measurement must also be rank one and linearly independent, and therefore extremal. Now, let $\Phi=\ketbra{\phi}{\phi}$ be the target generation state and $\Phi'$ be the implemented one. Their overlaps with the kernel states are also certified $\tr(\Phi' Z_{bk}') = \tr(\Phi Z_{bk})$, and therefore $\tr(\Phi'M_{b|y^\ast})=\tfrac{1}{d^2}$.

Finally, all implemented strategies labeled by the hidden variable $\lambda$ satisfy the witness bound on average. Linearity of the witness in \eqref{eq:full-witness} implies that, when saturated, each hidden component $\lambda$ must saturate the same witness bound. The generation distribution is therefore uniform even when conditioned on Eve's side information, thus proving $p_g=d^{-2}$. The overlaps and the kernels alone fix the generation statistics, which is why far fewer constraints than a full self-test are enough. \\

\textit{An explicit qubit witness}.--- We now provide a realization in the qubit case. A convenient choice of initial vectors is
\begin{align}
    \ket{u_0} = \ket{0} , \quad \ket{u_j}=\ket{0}+e^{i\theta_j}\ket{1},
\end{align}
for $\theta_j=\tfrac{2\pi}{3}(j-1)$ and $j=1,2,3$. Their four rank-one projectors are linearly independent. Unlike the general recipe above, here we take $\ket{s}=\ket{0}$, the construction only requires $\braket{s}{u_b}\neq 0$ and all these overlaps are equal to one, so $\ket{a_b}=\ket{u_b}$. Therefore, this leads to the generation state $\ket{\phi}=\ket{0}$ and to the extremal POVM
\begin{align}
    E_0 = \frac{1}{4}\ketbra{0}{0}, \quad E_j = \frac{7}{12}\ketbra{m_j}{m_j}, 
\end{align}
where $\ket{m_j}=\tfrac{1}{\sqrt{7}}(\sqrt{3}\ket{0}+2e^{i\theta_j}\ket{1})$. This POVM is, up to a rotation of the Bloch sphere, the one with which Ref.~\cite{bischof2017} obtained two bits from a qubit with a characterized source and an untrusted measurement.

For the black-box certificate, choose the five preparations,
\begin{align}\label{eq:states}
    \ket{\psi_0}=\ket{1}, \ \ket{\psi_j}=\frac{2\ket{0}-\sqrt{3}e^{i\theta_j}\ket{1}}{\sqrt{7}}, \ \ket{\psi_4} = \ket{0},
\end{align}
and write $\rho_i=\ketbra{\psi_i}{\psi_i}$. The first four lie in the corresponding kernels, whilst the fifth is the generation state that gives four equiprobable outcomes. The balancing weights can be found without adding auxiliary preparations. Now set $\alpha_1=\alpha_2=\alpha_3=a$. The condition $\sum_{i=0}^{4}\alpha_i\rho_i=\tfrac{1}{2}\mathds{1}_2$ becomes $\alpha_4+a\tfrac{12}{7} = \tfrac{1}{2}$ and $\alpha_0+a\tfrac{9}{7}=\tfrac{1}{2}$. %Any $0<a<\tfrac{7}{24}$ yields positive weights. 
The convenient choice $\alpha_0=\tfrac{1}{4}$ fixes $a=\tfrac{7}{36}$ and $\alpha_4=\tfrac{1}{6}$, no auxiliary states are needed.

The overlaps of the involved preparations are $\tr(\rho_0\rho_j)=\tfrac{3}{7}$, $\tr(\rho_j\rho_k)=\tfrac{13}{49}$ for $j\neq k$, $\tr(\rho_0\rho_4)=0$ and $\tr(\rho_j\rho_4)=\tfrac{4}{7}$. Hence, all witness coefficients $c_{ij}=2\alpha_i\alpha_j\sqrt{1-\tr(\rho_i\rho_j)}$ can be directly obtained. Finally, the ideal binary measurements are explicitly
\begin{align}
    M_{+|y_{ij}} = \frac{1}{2}\left(\mathds{1}_2+\frac{\rho_i-\rho_j}{\sqrt{1-\tr(\rho_i\rho_j)}}\right),
\end{align}
and $M_{-|y_{ij}} = \mathds{1}_2 - M_{+|y_{ij}}$. Writing $P=\sum_{b=0}^{3}p(b|b,y^\ast)$, the full witness from \eqref{eq:full-witness} becomes
\begin{align}
    W =& \frac{\sqrt{7}}{36}\left(S_{01}+S_{02}+S_{03}\right)+\frac{7}{108}\left(S_{12}+S_{13}+S_{23}\right) \nonumber \\
    &+\frac{1}{12}S_{04}+\frac{\sqrt{21}}{108}\left(S_{14}+S_{24}+S_{34}\right) - P \leq \frac{1}{2} .
\end{align}
The ideal realization attains $W=\tfrac{1}{2}$. By the overlap and kernel argument above, this certifies two bits of randomness, using five preparations, ten binary test measurements and one four-outcome generation measurement.

The same extremal POVM admits a shorter certificate: by using its four support projectors $\rho_x=E_x/w_x$ as preparations, with $\rho_0=\ketbra{0}{0}$ for generation, three binary measurement settings suffice. For this, as we detail in \appref{app.WC}, we take the construction from Drótos \textit{et al.}~\cite{Drotos2024} together with the kernel-penalty method for nonprojective measurements \cite{tavakoli2020self}. Writing $E_{xy}=p(+|x,y)-p(-|x,y)$, we define
\begin{align}
    S_C=\sum_{x=0}^{3}\sum_{y=0}^{2} C_{xy}E_{xy},
\end{align}
where $C_{i(i-1)}=-C_{i(j-1)}=7$ for $i\neq j$ with $i,j\in\{1,2,3\}$, and $C_{0y}=
3$ for $y\in\{0,1,2\}$. The completed compact witness is then
\begin{align}
    W_C = \frac{S_C}{12\sqrt{13}} + P - 2 \leq 1 .
\end{align}
At $W_C=1$, every hidden-variable component with $q(\lambda)>0$ must attain $S_C=12\sqrt{13}$ and $P=2$. The first condition fixes the preparation overlaps, and the second forces each effect to be supported on the corresponding preparation. Completeness then fixes the weights. Hence, every component yields $p(b|0,y^\ast)=\tfrac{1}{4}$. The compact witness therefore certifies two bits using four preparations, three binary test measurement settings and one four-outcome generation measurement. As we also show in \appref{app.WC}, the four preparations are necessary.

\begin{figure}
    \centering
    \includegraphics[width=\columnwidth]{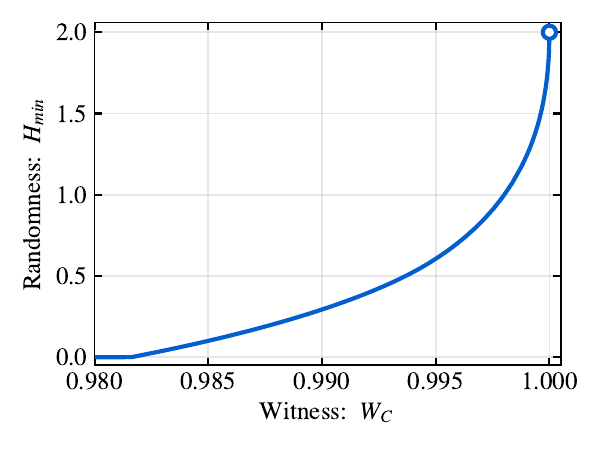}
    %\vspace{-0.9cm}
    \caption{\textit{Randomness with qubit communication.} Verified SDP bounds for the compact witness $W_C$. The white point is the analytically established two bits of randomness.}%\vspace{-0.7cm}}
    \label{fig:plot}
\end{figure}

Below saturation, we bound $H_{\rm min}$ for any observed value of the compact witness $W_C$. As detailed in \appref{app.sdp_relax} we use an SDP relaxation \cite{Tavakoli2024}, built from traces of products of the relevant operators \cite{pauwels2022}, strengthened by qubit-specific constraints \cite{navascues2015,navascues2015_2}. Every physical realization gives feasible moments, so maximization over the relaxed set yields a valid upper bound on Eve's guessing probability. The certifiable randomness bound away from witness saturation is illustrated in \figref{fig:plot}. The witness is able to certify non-zero randomness at the output for $W_{C} \gtrsim 0.9816$. The ideal endpoint of $2$ bits of randomness per generation round follows analytically. \\

\textit{Quantum side information}.--- So far, we assumed that the devices share classical randomness, which is natural when they hold no quantum memory. But a quantum adversary might not be bound by this. Alice, Bob and Eve might initially share a quantum state $\sigma_{ABE}$, so that Eve may in particular distribute entanglement between Alice's and Bob's devices. Upon receiving $x$, Alice applies a completely positive trace preserving map $\mathcal{A}_x^{A\rightarrow Q}$ and produces a $d$-dimensional output $\tau^x_{Q} = \tr_{BE}\left[\tau^x_{QBE}\right]$ which is sent to Bob, with $\tau^x_{QBE} = (\mathcal{A}_x^{A\rightarrow Q}\otimes \mathrm{id}_{BE})[\sigma_{ABE}]$. Bob then receives $y$ and applies a joint POVM $\{M_{b|y}\}_b$ on the register received from Alice $Q$ and his local register $B$, receiving $b$ as a measurement outcome. The observable correlations in Alice and Bob's laboratories are those from an entanglement-assisted prepare-and-measure scenario \cite{Pauwels2022_eapm,carceller2026Role},
\begin{align}\label{eq:eapm}
    p(b|x,y) = \tr\left[\tau^x_{QBE}(M_{b|y}\otimes \mathds{1}_{E})\right] .
\end{align}
Eve may measure $E$ with a local POVM $\{Z_e\}_e$, whose outcome is her guess, after learning the public generation pair. Her guessing probability for a fixed choice of inputs $(x^\ast,y^\ast)$ is then
\begin{align}
    p_g^{Q} = \max_{\{Z_b\}} \sum_b \tr\left[\tau^{x^{\ast}}_{QBE}(M_{b|y^\ast}\otimes Z_b)\right] .
\end{align}
Although the model allows for entanglement-assisted communication, we ask what happens to data that the classically correlated model \eqref{eq:born} already explains. Such data show no trace of entanglement, yet an adversary who prepares entangled devices may still predict the outcomes.

If the total number $n$ of preparations satisfies $n\leq d^2$, randomness cannot be certified from Bob's measurement outcomes. That is, because Alice can communicate $x$ exactly by dense coding. Bob can then output a preselected output for $(x,y)$ sampled according to $p(b|x,y)$ and known to Eve. The following sufficient condition applies for an arbitrary number of preparations.

\begin{result} \label{eq:res-2}
    Consider a finite $d$-dimensional PM experiment with quantum side information whose correlations admit a model from \eqref{eq:born}. Let $k$ inputs in Alice be used for randomness generation at Bob's outcome. If $d\geq 3$ and $k\leq d^2-2^{\lceil \log_2(2d) \rceil}$, randomness cannot be certified from any of those inputs. For $d\leq 2$ the same conclusion holds for arbitrarily many generation inputs.
\end{result}

Since $2^{\lceil\log_2(2d)\rceil}+1\leq d^2$ for every $d\geq3$, Result~\ref{eq:res-2} always covers at least one generation input. Any protocol that draws its randomness from a single preparation, including the one constructed above, whenever the correlations admit a realization of \eqref{eq:born} is therefore fully predictable against this adversary in every dimension.

For qubits, the statistics of arbitrary qubit preparations and measurements can be simulated exactly with shared randomness and two bits of communication~\cite{renner2023}, and dense coding fits these two bits into the qubit. %This matters even for our own qubit protocol, whose four preparations are the exact number that dense coding can label directly. 
For $d\geq 3$, Alice instead prepares the test inputs in Bob's laboratory remotely, using shared entanglement and a small classical message, and keeps the remaining dense-coding labels as flags for the generation inputs. A flag tells Bob to output an outcome that he agreed on with Eve in advance, so these outcomes are perfectly predictable while all statistics are reproduced. Embedding the states into real ones and using quantum colorings of real spheres~\cite{lalonde2026} keeps the number of remote-preparation messages at $2^{\lceil\log_2(2d)\rceil}$, which leaves room for $d^2-2^{\lceil\log_2(2d)\rceil}$ flag labels. The full proof is given in \appref{app.qside}. \\

\textit{Conclusion}.--- We have established that $2\log_2 d$ bits of randomness per generation round can be certified in every finite dimension in a PM scenario against classical side information. The construction combines an explicit pure state and rank-one extremal $d^2$-outcome POVM without assuming the existence of a SIC measurement, while a finite correlation witness certifies the unpredictability of the resulting uniform distribution \cite{navascues2023}. Our certification is not equivalent and requires less information than full self-testing. The pairwise overlaps certified by the preparation witness establish the Gram matrix of the measurement supports, fix their weights through completeness, and determine the generation probabilities. Consequently, additional reference preparations enforcing a particular implementation are unnecessary. A maximal witness violation forces the output to be uniform in every hidden-value strategy accessible to the adversary, turning observed uniformity into certified private randomness.

To illustrate the general framework in the qubit case, we made all ingredients explicit and reduced the protocol to four preparations, three binary tests, and one four-outcome generation measurement. In comparison, the protocol in Ref.~\cite{Mironowicz2024} requires four qubit preparations but certifies at most one trit of randomness. With the same number of preparations, our protocol attains the maximum of two bits from a qubit. Our SDP bounds show that randomness remains certifiable below the ideal witness score. This threshold corresponds to a white-noise visibility of about $99.1\%$ on the preparations, a demanding but feasible target that can be compared directly with the visibilities reported in PM experiments with POVMs~\cite{tavakoli2020self}.

Against an adversary who may entangle the devices, the situation is reversed. No randomness can be certified from qubit messages, and for $d\geq3$ the outcomes of up to $d^2-2^{\lceil\log_2(2d)\rceil}$ generation inputs, and in particular of any single one, are fully predictable. These conditions are sufficient and possibly not tight, but they already indicate that certification against quantum side information may require either an explicit assumption that the devices share no entanglement or correlations that genuinely need entanglement assistance to potentially bypass this security breach. 

Both routes deserve further study, and the classical setting leaves open questions of its own. Improving our SDP bounds and finding efficient higher-dimensional witnesses are important next steps. Since the number of preparations also limits the amount of certifiable randomness~\cite{ioannou2019}, reducing this resource while retaining maximal entropy is a natural problem in higher dimensions. Generalized entropy accumulation~\cite{metger2022} and its application to overlap-constrained PM protocols~\cite{carceller2025_improving} suggest a route toward finite-data certification. Furthermore, relaxing the strict dimension restriction to an almost-qudit constraint~\cite{pauwels2022} or considering a broadcasting scenario~\cite{sarubi2026prepare} could combine features of the PM and Bell scenarios. \\

\textit{Acknowledgments}.--- This work was partially funded by CEX2024-001490-S [MICIU/AEI/10.13039/501100011033], Fundació Cellex, Fundació Mir-Puig, and Generalitat de Catalunya through CERCA. CRiC acknowledges the funding from the European Union’s Horizon 2020 research and innovation programme under the Marie Sklodowska-Curie grant agreement No 101262877, Project TPSQCrypto. Views and opinions expressed are however those of the author(s) only and do not necessarily reflect those of the European Union or European Research Executive Agency. Neither the European Union nor the granting authority can be held responsible for them. RC acknowledges the Financiadora de Estudos e Projetos (FINEP Grant No. 1699/24 IIF-FINEP and Grant No. 1202023-FUNPEC/FINEP/UFRN/FWI), the Brazilian National Council for Scientific and Technological Development (CNPq, Grants No.403181/2024-0, and 301687/2025-0).

\bibliography{bibliography}

\appendix

\section{A compact qubit construction with four settings}
\label{app.WC}

Here we derive the compact qubit witness used in the main text, and show that four preparations are necessary to certify $2$ bits of randomness in a qubit dimension. 

\subsection{Witness construction}

We take the construction from Drótos \textit{et al.} \cite{Drotos2024} together with the kernel-penalty method for nonprojective measurements \cite{tavakoli2020self}. Writing $E_{xy}=p(+|x,y)-p(-|x,y)$, we define
\begin{align}
    S_C=\sum_{x=0}^{3}\sum_{y=0}^{2} C_{xy}E_{xy},
\end{align}
where $C_{xy}$ are the coefficients we need to specify now. The four target preparations of the compact witness are the support projectors of the qubit extremal POVM $\{E_b\}_b$. They have Bloch vectors $\vec{r}_0=(0,0,1)$ and $\vec{r}_j=\tfrac{1}{7}(4\sqrt{3}\cos\theta_j,4\sqrt{3}\sin\theta_j,-1)$ for $j=1,2,3$. They correspond to a rotation of the umbrella configuration of Appendix C in Ref.~\cite{Drotos2024} of $\pi$ around the $\sigma_y$ axis, with parameter $c=\tfrac{3}{7}$: the three off-axis states have the vertical component $\tfrac{c}{3}=\tfrac{1}{7}$. Its coefficient matrix gives
\begin{align}
    C = \begin{pmatrix}
        3 & 3 & 3 \\
        7 & -7 & -7 \\
        -7 & 7 & -7 \\
        -7 & -7 & 7
    \end{pmatrix} .
\end{align}
This four-row witness tests the four preparations. If all binary tests are non-trivial projective measurements with $B_y=M_{+|y}-M_{-|y}=\vec{v}_y\cdot \vec{\sigma}$ and $\vec{u}=\sum_y\vec{v}_y$, optimization over the preparation Bloch vectors gives $S_C\leq 3\abs{\vec{u}}+7\sum_{y=0}^2\abs{\vec{u}-2\vec{v}_y}$. Since $\abs{\vec{v}_y}^2=1$, then $\sum_y\abs{\vec{u}-2\vec{v}_y}^2=12-\abs{\vec{u}}^2$. Applying Cauchy-Schwarz yields
\begin{align}
    S_C \leq 3\abs{\vec{u}}+7\sqrt{3(12-\abs{\vec{u}}^2)} \leq 12\sqrt{13} .
\end{align}
Equality requires $\abs{\vec{u}}^2=\tfrac{9}{13}$ and $\vec{v}_i\cdot\vec{v}_j=-\tfrac{5}{13}$ for $i\neq j$, fixing the preparation overlaps. One attaining choice is given by the target states.  

The completed compact witness is
\begin{align}
    W_C = \frac{S_C}{12\sqrt{13}} + P -2 \leq 1 ,
\end{align}
where we added the penalizing term $P-2$, with $P=\sum_{b=0}^{3}p(b|b,y^\ast)$, to self-test the extremal POVM. Since $\rho\preceq \mathds{1}$, we have that $P\leq\sum_{b}\tr(M_{b|y^\ast})\leq 2$. For the target preparations, choosing $M_{b|y\ast}$ gives $P=\sum_b w_b = 2$. Thus, the target realization attains $W_C = 1$. 

At $W_C=1$, every hidden strategy $\lambda$ must saturate both $S_C = 12\sqrt{13}$ and $P=2$. Suppressing $\lambda$ we have
\begin{align}
    2-P = \sum_{b=0}^{3}\tr\left[\left(\mathds{1}_2 - \rho_b\right)M_{b|y^\ast}\right] = 0.
\end{align}
Each term is nonnegative, so $M_{b|y^\ast}=t_b \rho_b$ for some $t_b \geq 0$. Since $\tr(\rho_b\rho_c)=\tr(P_bP_c)$, the Gram matrix argument from the main text gives $t_0=\tfrac{1}{4}$ and $t_j=\tfrac{7}{12}$ for $j=1,2,3$. In particular, $\tr(\rho_0\rho_j)=\tfrac{3}{7}$ and hence $p(b|0,y^\ast,\lambda)=t_b\tr(\rho_0\rho_b)=\tfrac{1}{4}$ for all outcomes, leading to $p_g=\tfrac{1}{4}$.

At $W_C=1$, every non-zero hidden-variable component must attain $S_C=12\sqrt{13}$ and $P=0$. The first condition fixes the preparation overlaps, and the second fixes the generation-effect supports and weights. Hence, every component yields $p(b|4,y^\ast)=\tfrac{1}{4}$. The compact witness therefore certifies two bits using five preparations, three binary test measurement settings and one four-outcome generation measurement. These are sufficient resource counts, no claim of global minimality is needed.

\subsection{Necessary qubit preparations}

With at most three preparation inputs, every qubit behavior in a PM scenario admits a realization with $p_g\geq \tfrac{1}{3}$. This holds for an arbitrary number of measurement settings and outcomes.

Fix $\lambda$ and suppress it in the notation. Any set of at most three Bloch vectors lies in an affine plane. Choosing the $z$ axis normal to this plane, we can write
\begin{align}
    \vec{r}_x = (s\vec{u}_x,h), \quad s=\sqrt{1-h^2}, \quad \abs{\vec{u}_x}\leq 1,
\end{align}
where $\vec{u}_x\in\mathds{R}^2$ and $h$ is common to all preparations. If $s=0$, take $\vec{u}_x=0$ for all $x$.

Replace $\rho_x$ by the state $\rho_x'$ with Bloch vector $(\vec{u}_x,0)$. Writing $\vec{\sigma}_{\perp}=(\sigma_x,\sigma_y)$, we replace every effect $M=M_{b|y}$ by $M_{b|y}'$ according to 
\begin{align}
    M=&a\mathds{1}_2 + \vec{m}\cdot\vec{\sigma}_\perp + m_z\sigma_z , \\
    M'=&(a+hm_z)\mathds{1}_2 + s \vec{m}\cdot\vec{\sigma}_\perp .
\end{align}
The map is linear and fixes the identity, so it preserves completeness. Positivity of $M'$ follows from Cauchy-Schwarz, and $M\succeq 0$, since
\begin{align}
    s\abs{\vec{m}} - hm_z \leq \sqrt{\abs{\vec{m}}^2 + m_z^2}\leq a .
\end{align}
For every preparation and effect, we have
\begin{align}
     \tr(\rho_x' M') = a + hm_z + s\vec{u}_x\cdot \vec{m} =\tr(\rho_x M) .
\end{align}
Here the dimension bound alone allows us to change both the preparations and the measurements. The transformation can change the preparation overlaps, so it need not respect the additional overlap constraint used in \cite{ioannou2019}.

The generation effects $F_b=M_{b|y}'$ now lie in the three-dimensional real span of $\mathds{1}_2,\sigma_x,\sigma_y$. Consider only the nonzero effects. If there are more than three, they satisfy a nontrivial real linear relation $\sum_b c_b F_b = 0$. Since $\tr(F_b)>0$, taking the trace shows that the $c_b$ have both signs. The inequalities $1+tc_b\geq 0$ therefore define a bounded interval $[t_-,t_+]$ with $t_-<0<t_+$. Throughout this interval,
\begin{align}
    F_b(t) = (1+tc_b)F_b \succeq 0 , \quad \sum_b F_b(t) = \mathds{1}_2 .
\end{align}
At each endpoint at least one effect vanishes. By linearity in $t$, the POVM at $t=0$ is a convex combination of the two endpoint POVMs. Iterating gives a mixture of POVMs with at most three nonzero effects each.

For each $\lambda$, draw the mixture label independently of the inputs and reveal it to Eve. Averaging over the label recovers all probabilities producible in a PM scenario assisted by shared randomness. In each component, Eve can guess the most likely of at most three outcomes, so $p_g\geq \tfrac{1}{3}$. Thus, at most $\log_2 3 < 2$ bits can be certified against classical side information, establishing that four preparation inputs are necessary and sufficient to certify two bits from a qubit.

\section{SDP relaxation}
\label{app.sdp_relax}

The SDP relaxation method used to certify the two bits of randomness with the compact qubit witness works as follows. For each value of $\lambda$, define the list of relevant operators $ O^{(\lambda)}=\{\mathds{1}_2,\{\rho_x^{(\lambda)}\}_{x=0}^3,\{M_{+|y}^{(\lambda)}\}_{y=0}^2,\{M_{b|y^\ast}^{(\lambda)}\}_{b=0}^2\}$ where the remaining effects are defined by $M_{-|y}^{(\lambda)}=\mathds{1}_2-M_{+|y}^{(\lambda)}$ and $M_{3|y^\ast}^{(\lambda)}=\mathds{1}_2-\sum_{b=0}^2M_{b|y^\ast}^{(\lambda)}$. Let $\mathcal S_k^{(\lambda)}$ contain the identity and all products of at most $k$ operators from $ O^{(\lambda)}$. Then, we construct a sub-normalized moment matrix with elements $\Gamma^{(\lambda)}_{u,v}=q(\lambda)\tr(uv^\dagger)$, where $u,v\in\mathcal{S}_k^{(\lambda)}$ are words included in the sampled monomial list. For any real coefficients $a_u$, we have $\sum_{u,v}a_u\Gamma^{(\lambda)}_{u,v}a_v=q(\lambda)\tr(A^\dagger A)\geq0$, where $A=\sum_u a_u u$. Thus, every physical realization satisfies $\Gamma^{(\lambda)}\succeq0$. The probabilities are linear in these moments, and are recovered from $p(b|x,y)=\sum_\lambda \Gamma^{(\lambda)}_{\rho_x,M_{b|y}}$. State normalization and purity imply $\Gamma^{(\lambda)}_{\rho_x,\rho_x}=\Gamma^{(\lambda)}_{\rho_x,\mathds{1}_2}=q(\lambda)$, while $\Gamma^{(\lambda)}_{\mathds{1}_2,\mathds{1}_2}=2q(\lambda)$. Also, in our case it suffices to treat dichotomic measurements as rank-one projectors, leading to $\Gamma^{(\lambda)}_{M_{+|y},M_{+|y}}=\Gamma^{(\lambda)}_{M_{+|y},\mathds{1}}=q(\lambda)$. Further linear equalities follow from projectivity and cyclicity of the trace. 

So far, these conditions alone do not strictly impose the qubit dimension yet. For that, we also use the identity
\begin{align}\label{eq:sdp-qubit-identity}
    2\mathrm{Re}\tr(PQS)
    =\tr(PQ)+\tr(PS)+\tr(QS)-1,
\end{align}
valid for any three rank-one qubit projectors $P,Q,S$. It follows directly by writing each projector as $\tfrac{1}{2}(\mathds{1}_2+\vec{r}\cdot\vec{\sigma})$, with a unit Bloch vector $\vec{r}$ and the vector of Pauli matrices $\vec{\sigma}$. We impose \eqref{eq:sdp-qubit-identity} in each moment matrix for every triple of distinct operators in $\{\rho_x\}_{x=0}^3\cup\{M_{+|y}\}_{y=0}^2$.

Positivity of the four-outcome measurement is accounted for through the localizing matrices with elements $(\Upsilon_b^{(\lambda)})_{u,v}=q(\lambda) \tr\small(u^\dagger M_{b|y^\ast}^{(\lambda)} v\small)$, for $u,v\in\mathcal S_{k-1}^{(\lambda)}$. By construction again, these satisfy $\Upsilon_b^{(\lambda)}\succeq0$. The fourth matrix uses the polynomial expression for $M_{3|y^\ast}^{(\lambda)}$ above. No projectivity is imposed on this measurement. We use $k=2$, so all entries in the localizing matrices $\Upsilon_b^{(\lambda)}$ occur among the moments of main moment matrices $\Gamma^{(\lambda)}$. Existence of matrices satisfying these conditions is a necessary condition for a qubit realisation and can be decided by SDP. It thus defines a finite outer approximation of the set of qubit correlations.

The compact witness is expressed in terms of the moments as
\begin{align}
    W_C[\Gamma]=&\frac{1}{12\sqrt{13}}
    \sum_{x=0}^3\sum_{y=0}^2 \sum_\lambda C_{xy}
    \left[\Gamma^{(\lambda)}_{\rho_x,M_{+|y}}-\Gamma^{(\lambda)}_{\rho_x,M_{-|y}}\right]\nonumber\\
    &+\sum_{b=0}^3 \sum_\lambda \Gamma^{(\lambda)}_{\rho_b,M_{b|y^\ast}} - 2.
\end{align}
Finally, Eve's guessing probability can be similarly obtained from the moments, removing the $\max_b$ function by including only the relevant maximal strategies for each outcome $\lambda=b$ \cite{Bancal2014}. Given an observed bound on $W_C\geq W_{\rm obs}$ and a well-constructed set of moment matrices $\{\Gamma^{(\lambda)}\}_\lambda$ and localizing matrices $\{\Upsilon_b^{(\lambda)}\}_{b,\lambda}$, we obtain the SDP
\begin{align}\label{eq:sdp-guessing}
    p_g^{\rm SDP}=\!\!\max_{\{\Gamma,\Upsilon,q\}}
    & \ \sum_{\lambda} \Gamma^{(\lambda)}_{\rho_0,M_{\lambda|y^\ast}}\\
    \text{s.t.}\quad & \ \Gamma^{(\lambda)}\succeq0,\quad q(\lambda)\geq0, \quad \sum_{\lambda}q(\lambda)=1\nonumber\\
    &\ \Upsilon_b^{(\lambda)}\succeq0, \quad W_C[\Gamma]\geq W_{\rm obs}. \nonumber
\end{align}
Every compatible physical strategy yields a feasible point whose objective is at least its guessing probability. Consequently, $p_g\leq p_g^{\rm SDP}$ and $H_{\rm min}\geq-\log_2\!\left(p_g^{\rm SDP}\right)$. 

We built the SDP in \eqref{eq:sdp-guessing} in Python using MOMPY \cite{mompy} with CVXPY \cite{cvxpy}, and solved it with MOSEK \cite{mosek}. The results are shown in the main text.

\section{Quantum side information}
\label{app.qside}

To prove Result 2 from the main text, consider a finite PM experiment with preparation input $x$, measurement setting $y$ and outcome $b$. We assume that the observed probabilities admit the decomposition
\begin{align}
    p(b|x,y) &= \sum_{\lambda}q(\lambda)p(b|x,y,\lambda) , \label{eq:obs_prob} \\ 
    p(b|x,y,\lambda) &= \tr\left(\rho_x^{(\lambda)}M_{b|y}^{(\lambda)}\right). \nonumber
\end{align}
Here $\lambda$ is the classical variable shared by Alice and Bob. Its distribution $q(\lambda)$ is independent of the inputs. For each $\lambda$, $\rho_x^{(\lambda)}$ is a state on $\mathds{C}^d$ and $\{M_{b|y}^{(\lambda)}\}_b$ is a POVM on the same space.

\eqref{eq:obs_prob} constrains the observed probabilities. To assess their security against quantum side information, we must consider every implementation allowed by the entanglement-assisted PM scenario. In this model, Alice applies a completely positive trace preserving map $\mathcal{A}_x^{A\rightarrow Q}$ and produces a $d$-dimensional output $\tau^x_{Q} = \tr_{BE}\left[\tau^x_{QBE}\right]$ with $\tau^x_{QBE} = (\mathcal{A}_x^{A\rightarrow Q}\otimes \mathds{1}_{BE})[\sigma_{ABE}]$ which is sent to Bob. Bob then receives $y$ and applies a joint POVM $\{M_{b|y}\}_b$ on the register received from Alice $Q$ and his local register $B$, receiving $b$ as a measurement outcome. Only $Q$ is restricted to dimension $d$. Eve learns $x$ and $y$ only after Bob has produced $b$ and can then measure $E$.

Let $\{x_{j}^{\ast}\}_{j=1}^{k}$ be any prescribed set of distinct preparation inputs used for randomness generation. For $d=1,2$ we allow any $k$. For $d\geq 3$ we assume 
\begin{align}
    k\leq d^2 - 2^{\lceil \log_2(2d)\rceil} .
\end{align}
We will construct one implementation that reproduces $p(b|x,y)$ for all $b,x,y$ and lets Eve predict Bob's outcome with certainty for every $x\in\{x_{j}^{\ast}\}_{j=1}^{k}$ and every $y$. We call the remaining preparations $x\notin\{x_{j}^{\ast}\}_{j=1}^{k}$ test inputs; their number is not restricted.

Before the inputs are chosen, Alice, Bob and Eve receive the same $\lambda$, drawn from $q(\lambda)$. We give the construction for each fixed $\lambda$ and average over $\lambda$ at the end.

For $d=1$, the only state is $\rho_x^{(\lambda)}=\mathds{1}_1$. Thus, $p(b|x,y,\lambda)$ is independent of $x$. Before the inputs are chosen, Bob and Eve share one outcome for each $y$, sampled from this distribution. Bob outputs this entry for his setting and Eve reads the same entry once she learns $y$.

\subsection{Qubit messages}

For any family of qubit states and POVMs, Ref.~\cite{renner2023} gives an exact classical simulation with shared randomness and two bits of communication. Applying their result at fixed $\lambda$ gives
\begin{align}
    \tr\left(\rho_x^{(\lambda)}M_{b|y}^{(\lambda)}\right) = \sum_{\nu}q(\nu|\lambda)\sum_{m=1}^{4}p(m|x,\lambda,\nu)p(b|m,y,\lambda,\nu).
\end{align}
The additional variable $\nu$ supplies the shared randomness for the simulation. Its distribution may depend on $\lambda$ and is independent of the inputs. Alice uses $x,\lambda,\nu$ to choose the message $m\in\{1,2,3,4\}$. Bob uses $m,y,\lambda,\nu$ to choose $b$.

Once the classical simulation is in place, all correlations can be reproduced by deterministic responses. Namely, for each fixed $\lambda,\nu$, draw two tables $f$ and $g$ as follows. For each $x$, draw $m=f(x)$ from $p(m|x,\lambda,\nu)$, and for every $m$ and $y$ draw $b=g(m,y)$ from $p(b|m,y,\lambda,\nu)$. Drawing all entries independently conditioned on $\lambda,\nu$, their joint distribution is
\begin{align}
    p(f,g|\lambda,\nu) = \prod_{x} p(f(x)|x,\lambda,\nu) \prod_{m,y}p(g(m,y)|m,y,\lambda,\nu).
\end{align}
Making $m=f(x)$ and averaging over all deterministic choices $f$ and $g$ leads to
\begin{align}
    \sum_{f,g}p(f,g|\lambda,\nu)\delta_{b,g(f(x),y)} = \sum_{m=1}^{4}p(m|x,\lambda,\nu)p(b|m,y,\lambda,\nu) .
\end{align}
Thus the parties need only share a single pair $(f,g)$ drawn from $p(f,g|\lambda,\nu)$.

If the channel could carry $4$ message labels, the simulation straightforwardly rules out any randomness at the output. However, our initial assumption concerns a qubit channel. The entanglement assistance from considering quantum side information does the trick and permits the simulation even with only a qubit restriction through dense coding. More explicitly, let Alice and Bob share the maximally entangled state $\ket{\Phi^{+}}=\tfrac{1}{\sqrt{2}}(\ket{00}+\ket{11})$. Upon receiving $x$, Alice computes $m=f(x)$, encodes each message $m$ applying $\{\mathds{1},\sigma_x,\sigma_y,\sigma_z\}$ to her half and sends it to Bob. Bob then performs a Bell-state measurement, perfectly decoding $m$, thus being able to compute $b=g(m,y)$ perfectly. Once Eve learns $x$ and $y$, she computes $g(f(x),y)$ and gets the exact same output as Bob. 

\subsection{Messages of dimension $d\geq3$}

We handle the $d\geq 3$ cases with the aid of two operational observations.

\begin{lemma}[Remote preparation from twirling, Ref.~\cite{hayashi2003}]\label{lemma_remote}
    Suppose some fixed unitaries $U_1,\ldots,U_N$ satisfy
    \begin{align}\label{eq:twirl}
        \frac{1}{N}\sum_{m=1}^{N}U_m \tau_x U_m^\dagger = \frac{\mathds{1}}{D},
    \end{align}
    for every target state in a set $\{\tau_x\}_x$. Then, each $\tau_x$ can be prepared exactly in Bob's laboratory using a shared maximally entangled state of local dimension $D$ and one $N$-valued classical message.
\end{lemma}

Indeed, Alice measures her half of the maximally entangled state with the POVM $F_m=\tfrac{D}{N}(U_m\tau_xU_m^\dagger)^{T}$ (transpose in the Schmidt basis), which is complete by \eqref{eq:twirl}. Outcome $m$ occurs with probability $1/N$ and leaves Bob with $U_m\tau_xU_m^\dagger$, which he rotates back after receiving $m$.

\begin{lemma}[Separate generation flags]\label{lemma_flag}
    Suppose $p(b|x,y)$ has a realization whose preparation states admit the protocol of Lemma \ref{lemma_remote} with $N$ messages. If $N+k\leq d^2$, any prescribed $k$ inputs admit one compatible $d$-dimensional entanglement-assisted implementation whose outcomes on these inputs are predictable after learning $x$ and $y$.
\end{lemma}

To see this, before the inputs are chosen, let Bob and Eve share, for each generation input $x_j^\ast$ ($j=1,\dots,k$), a list containing one preselected outcome sampled according to $p(b|x_j^\ast,y)$ for each setting $y$. For $x\notin \{x_j^\ast\}_{j=1}^{k}$, Alice performs remote preparation and obtains an $N$-valued message; for $x\in \{x_j^\ast\}_{j=1}^{k}$, she instead selects a distinct flag identifying $j$. These are $N+k$ distinct labels. Using an additional maximally entangled pair of local dimension $d$, she dense-codes the selected message or flag into one of $d^2$ orthogonal states and sends only her $d$-dimensional half \cite{werner2001_tp}. Bob decodes the label with a generalized Bell measurement. If it is a remote-preparation message $m$, he applies $U_m^\dagger$ to his half of the $D$-dimensional entangled state, which then holds $\tau_x$, and measures it. If it is a flag, he outputs the stored outcome for his setting $y$, and Eve predicts it with certainty after learning $y$. Alice's operation is a CPTP map with a $d$-dimensional output and Bob's procedure is a POVM on $QB$, so this is an admissible implementation of \eqref{eq:eapm}.

It remains to construct a realization requiring sufficiently few remote-preparation messages. We first fix $\lambda$. Since the remote-preparation result we use applies only to real states, define $\mathcal{R}(A) = \mathds{1}_2\otimes \text{Re}A - i \sigma_y\otimes \text{Im} A$ \cite{McKague2009}, a real representation satisfying $\mathcal{R}(AB)=\mathcal{R}(A)\mathcal{R}(B)$, $\mathcal{R}(A^\dagger)=\mathcal{R}(A)^T$ and $\tr\mathcal{R}(A)=2\,\text{Re}\tr A$. Now choose $N=2^{\lceil\log_2(2d)\rceil}$, which is the smallest power of two no smaller than $2d$. We then enlarge the states to
\begin{align}
    \tilde{\rho}_x = \begin{pmatrix}
        \tfrac{1}{2}\mathcal{R}(\rho_x) & 0 \\
        0 & 0_{N-2d}
    \end{pmatrix},
\end{align}
where $0_{N-2d}$ denotes a square zero matrix of size $N-2d$. For the measurements, define
\begin{align}
    \tilde{M}_{b|y} = \begin{pmatrix}
        \mathcal{R}(M_{b|y}) & 0 \\
        0 & \delta_{b,b_0}\mathds{1}_{N-2d}
    \end{pmatrix},
\end{align}
where $b_0$ is a fixed outcome of each measurement. The probabilities $\tr(\tilde{\rho}_x\tilde{M}_{b|y})=\tr(\rho_x M_{b|y})$ remain unchanged, since $\tr[\tfrac12\mathcal{R}(\rho_x)\mathcal{R}(M_{b|y})]=\tfrac12\tr\mathcal{R}(\rho_xM_{b|y})=\tr(\rho_xM_{b|y})$. For this power-of-two dimension, Theorems~1.7 and 1.8 of Ref.~\cite{lalonde2026}, on quantum colorings of the real sphere $S^{N-1}$, provide a finite dimension $r$ and fixed unitaries $U_1,\ldots,U_N$ on $\mathbb{C}^N\otimes\mathbb{C}^r$ such that $\sum_{m}U_m(\ketbra{v}{v}\otimes\mathds{1}_r)U_m^\dagger=\mathds{1}_{Nr}$ for every real unit vector $v\in\mathbb{R}^N$. Applying this identity to a real spectral decomposition of $\tilde{\rho}_x$ gives
\begin{align}
    \sum_{m=1}^{N}U_m\left(\tilde{\rho}_x\otimes\mathds{1}_r\right)U_m^\dagger = \mathds{1}_{Nr}.
\end{align}
Thus, $\tau_x=\tilde{\rho}_x\otimes\frac{\mathds{1}_r}{r}$ satisfies Lemma \ref{lemma_remote} with $D=Nr$. Letting Bob measure $\tilde{M}_{b|y}\otimes \mathds{1}_r$ reproduces the observed probabilities using $N$ remote-preparation messages. Lemma~\ref{lemma_flag} therefore applies with $k=d^2-2^{\lceil\log_2(2d)\rceil}\geq1$, because $2^{\lceil\log_2(2d)\rceil}+1\leq d^2$ holds for every $d\geq 3$ (with equality for $d=3$). To include shared randomness, we apply the construction for each value of $\lambda$ and let Eve hold $\lambda$. For every value of $\lambda$, Eve still predicts with certainty the value of $b$ at $x\in\{x_j^\ast\}_{j=1}^{k}$.

\end{document}